\documentclass[journal]{IEEEtran}

\usepackage{amsmath,amssymb,amsthm}
\usepackage{graphicx}
\usepackage{booktabs}
\usepackage{multirow}
\usepackage{xcolor}
\usepackage{cite}
\usepackage{url}
\usepackage{tikz}
\usetikzlibrary{arrows.meta,positioning,fit,calc}
\usepackage{pgfplots}
\pgfplotsset{compat=1.16}
\usepackage[colorlinks=true, linkcolor=black, citecolor=black, urlcolor=blue!55!black]{hyperref}  % DOIs and URLs clickable
\definecolor{lawblf}{HTML}{D95319}  % fixed-bound BLF, as in the plotted figures

\newtheorem{assumption}{Assumption}
\newtheorem{theorem}{Theorem}
\newtheorem{lemma}{Lemma}
\newtheorem{proposition}{Proposition}
\newtheorem{corollary}{Corollary}
\newtheorem{remark}{Remark}
\newtheorem{problem}{Problem}

\newcommand{\R}{\mathbb{R}}
\newcommand{\norm}[1]{\left\lVert #1 \right\rVert}
\newcommand{\sat}{\operatorname{sat}}
\newcommand{\wrap}{\operatorname{wrap}}

\begin{document}

\title{Delay-Robust Tracking Control of Quadruped Robots via Adaptive Error Bounds}

\author{Gerardo~Flores,~\IEEEmembership{Senior Member,~IEEE}%
\thanks{This work was supported in part by a Texas A\&M International University Presidential Research Development Award (PRDA) and by the NVIDIA Academic Grant Program, and used the NSF ACCESS allocation CIS250630.}
\thanks{G. Flores is with the RAPTOR Lab, Texas A\&M International University, Laredo, TX, USA (e-mail: gerardo.flores@tamiu.edu).}
\thanks{Control implementation: \url{https://github.com/gfloresc/go2-body-control}. Supplementary video: \url{https://youtu.be/YFgnZEeLSWc}.}}

\markboth{}{Flores: Delay-Robust Tracking Control of Quadruped Robots via Adaptive Error Bounds}

\maketitle

\begin{abstract}
Commercial quadruped robots such as the Unitree Go2 provide a body-velocity interface that simplifies trajectory tracking but leaves the underlying locomotion dynamics largely unknown. To address gait-induced delays, input limitations, and disturbances, we develop a barrier Lyapunov function (BLF) controller combined with an extended high-gain observer for disturbance estimation. The key idea is to adapt the tracking error bound rather than allow the barrier gain to grow excessively. We establish prescribed-bound tracking in the delay-free case and show that adapting the bound keeps the feedback gain bounded, yielding an explicit delay margin. Simulations in MuJoCo with a learned locomotion policy reveal how gait-induced delays limit the observer bandwidth, while a robot emulator reproducing the measured locomotion response and communication latency demonstrates the limitations of fixed-bound BLF control. Experiments on a Unitree Go2 PRO commanded over WebRTC demonstrate centimeter-level tracking accuracy at speeds up to 0.9~m/s. Under command pulses and physical disturbances, the proposed controller exhibits delay robustness comparable to proportional feedback while reducing tracking deviations and avoiding the oscillations observed with conventional fixed-bound BLF control.
\end{abstract}


% ===========================================================================

\begin{figure}[!t]
\centering
\includegraphics{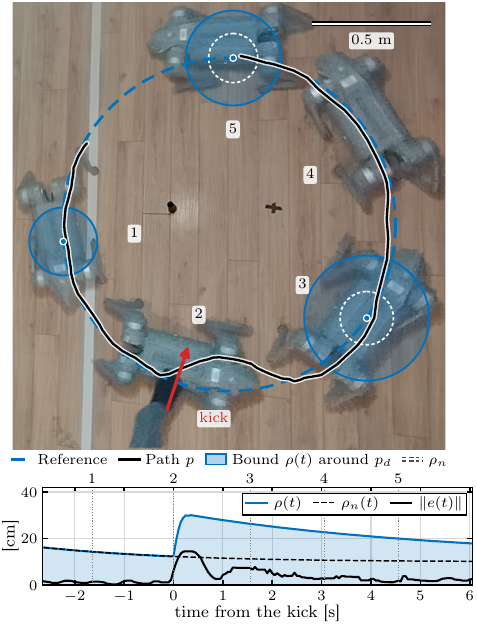}
\caption{Experiment: circular tracking on the real Go2 ($R=0.7$~m, 0.5~m/s) with the adaptive bound, captured at five instants by an overhead camera. The blue disks represent the bound $\rho(t)$ around the reference position $p_d$. A foot kick (2) pushes the robot toward the center, widening the bound rather than increasing the feedback gain (3, 4), and the bound gradually contracts as the robot returns to the reference path (5). Bottom: tracking error $\norm{e}$, adaptive bound $\rho$, and nominal bound $\rho_n$ over time relative to the kick. Overlays are aligned with the camera image by fitting the logged trajectory to the observed robot positions.}
\label{fig:teaser}
\end{figure}

\section{Introduction}
\IEEEPARstart{C}{ommercial} quadruped robots such as the Unitree Go2 \cite{unitree_go2} rely on proprietary locomotion controllers that provide robust walking through a simple body-velocity interface with forward, lateral, and yaw commands. While this interface enables trajectory tracking without joint-level control, contact modeling, or retraining of the locomotion policy, it poses several control challenges. The underlying locomotion dynamics are largely unknown, commands take effect after a delay, small velocity commands may fail to initiate walking, and external disturbances affect the robot's motion. Together with odometry drift and persistent gait-induced body oscillations, these challenges make exact asymptotic tracking difficult to achieve in practice. Moreover, when operating near people or obstacles, a small average tracking error is not enough; it is equally important to establish how far the robot may deviate from its intended trajectory.

Prescribed-performance control offers a natural way to establish such a limit by confining the position error within a time-varying bound, $\norm{e(t)}<\rho(t)$. By initially accommodating the tracking error and gradually contracting toward the desired accuracy, the bound prescribes both transient and steady-state performance. However, conventional barrier-based controllers enforce this bound by increasing the feedback gain, potentially without limit, as the error approaches the boundary. Commercial quadrupeds cannot always provide the control authority and responsiveness that this mechanism demands. With limited velocity commands and delays in locomotion and wireless communication, aggressive feedback can lead to sustained oscillations or even instability, so the mechanism intended to enforce the bound may itself compromise tracking performance. We address this limitation by adapting the bound rather than allowing excessive gain growth. The bound temporarily widens to accommodate disturbances while keeping the feedback gain bounded, and then gradually returns to its nominal value as the tracking error decreases.

\subsection{Related Work}
Barrier Lyapunov functions (BLFs) with constant \cite{tee2009blf} or time-varying \cite{tee2011timevarying} constraints, prescribed performance control \cite{bechlioulis2008ppc,bu2023ppcsurvey}, and funnel control \cite{ilchmann2002funnel,berger2021funnel} provide systematic ways to confine the tracking error within prescribed bounds. Enforcing these bounds, however, relies on sufficient control authority, as the feedback gains may grow unbounded near the boundary. To relax feasibility requirements, \cite{zhao2019feasibility} removes the conditions on the virtual controls in state-constrained BLF designs, while funnel control accommodates input saturation, initially under feasibility conditions \cite{hopfe2010funnelsat} and more recently by widening the funnel during saturation \cite{berger2024inputfunnel}. Beyond input limitations, prescribed performance has been established under unknown but bounded delays \cite{bikas2023delays}, whereas \cite{berger2025ppcdelays} expands the performance envelope when large, known delays compromise tracking. An alternative approach enforces safety through control barrier functions \cite{ames2019cbf}, which filter control commands and have been extended to sampled-data systems and input delays through robustness margins and state prediction \cite{singletary2020sampled,molnar2023delay}. Although these developments address practical limitations of constraint enforcement, none directly targets the boundedness of the barrier feedback gain. Since bounded gains are key to establishing delay robustness \cite{yorke1970,halanay1966,fridman2014}, we develop an adaptive bound with this property in mind.

While adapting the error bound limits the growth of the barrier gain, disturbance estimation can further reduce the need for large feedback corrections. High-gain and extended high-gain observers (EHGOs) \cite{khalil2014hgo,freidovich2008performance,khalil2017ehgo}, disturbance observers \cite{sariyildiz2020dob}, and extended state observers \cite{han2009adrc} estimate unmodeled dynamics to recover nominal control performance. Their effectiveness, however, depends on the observer bandwidth, which is limited by measurement noise, sampling, and unmodeled delays \cite{khalil2014hgo,sariyildiz2020dob}. This limitation is particularly relevant to walking robots, where the gait itself delays the locomotion response. Advances in model predictive control \cite{dicarlo2018cheetah,grandia2023perceptive} and learning-based locomotion \cite{hwangbo2019learning,rudin2022learning,miki2022wild} have made body-velocity tracking robust, with learned policies extending it to rough terrain \cite{lee2020terrain} and varying robot dynamics \cite{kumar2021rma}. Accurate velocity tracking, however, does not prevent drift in the position and yaw estimates derived from leg kinematics and inertial measurements \cite{bloesch2012state}. This drift motivates exteroceptive measurements \cite{camurri2020pronto} and remains a limitation when only the robot's odometry is available, as in this work.

\subsection{Contributions}
Building on the widening funnels of \cite{berger2024inputfunnel} and the delay-adapted performance envelopes of \cite{berger2025ppcdelays}, we follow a different principle by adapting the error bound directly to the measured tracking error, without prior knowledge of input saturation or delay. By keeping the barrier gain bounded, this adaptation provides an explicit delay margin and addresses a fundamental limitation of conventional BLF control. To the best of our knowledge, this is the first prescribed-bound tracking approach with an explicit delay-robustness guarantee experimentally validated on a commercial quadruped through its body-velocity interface. The main contributions are as follows:
\begin{enumerate}
\item A BLF tracking controller with an adaptive bound that widens as needed to keep the normalized error below a prescribed level and the feedback gain bounded. We establish exponential convergence to a neighborhood of the origin for input delays below an explicit margin (Section~\ref{sec:adaptive}).
\item A closed-loop analysis of the BLF controller with a per-axis EHGO. We establish prescribed-bound tracking under a feasibility condition and characterize how gait-induced delays limit the observer bandwidth (Section~\ref{sec:control}).
\item Experimental validation on a Unitree Go2 PRO through its WebRTC interface, with a common control implementation across simulation, robot emulation, and hardware experiments. We demonstrate centimeter-level tracking accuracy along circular trajectories at speeds up to 0.9~m/s and compare the robustness of the adaptive bound with that of the proportional law and the fixed-bound BLF under repeatable test pulses and foot kicks (Sections~\ref{sec:simulation} and~\ref{sec:experiments}).
\end{enumerate}

% ===========================================================================
\section{Modeling and Problem Statement}\label{sec:problem}
Since low-cost commercial quadrupeds typically do not provide access to their underlying locomotion controllers, we describe the robot dynamics at the trunk level, where body-velocity commands are available. Let $p = [p_x, p_y]^\top \in \R^2$ and $\psi$ denote the planar position and heading of the trunk, respectively, and let $u = [v_x, v_y, \omega_z]^\top$ be the body-velocity command, with planar component $u_{xy} = [v_x, v_y]^\top$. The trunk motion is described by
\begin{equation}\label{eq:model}
\dot p = R(\psi)\, u_{xy} + \sigma_{xy}, \qquad \dot\psi = \omega_z + \sigma_\psi,
\end{equation}
where $R(\psi)\in SO(2)$ transforms body-frame velocities into the world frame. The lumped disturbance $\sigma = [\sigma_{xy}^\top, \sigma_\psi]^\top$ accounts for deviations from the ideal velocity response arising from gait-induced delays and lag, uncertain channel gains, the walking-start deadband, drift, terrain slopes, and external disturbances. In practice, velocity commands are subject to both magnitude limits, $\norm{u_{xy}} \le \bar u$ and $|\omega_z| \le \bar\omega$, and rate limits. Moreover, the trunk pose $x = [p^\top, \psi]^\top$ is available only through odometry measurements $z$, sampled at intervals $T_s$ and subject to latency and drift. While the theoretical analysis assumes $z=x$, the controller relies on these measurements in practice. Rather than explicitly modeling the uncertain locomotion dynamics, we assume bounds on the lumped disturbance, its rate of change, and the reference velocities, as formalized in the following assumption.

\begin{assumption}\label{ass:dist}
The lumped disturbance $\sigma$ is continuously differentiable and satisfies $\norm{\sigma_{xy}(t)} \le M_0$, $|\sigma_\psi(t)| \le M_{0,\psi}$, $\norm{\dot\sigma_{xy}(t)} \le M_1$, and $|\dot\sigma_\psi(t)| \le M_{1,\psi}$ for all $t \ge 0$. The reference velocities are bounded, with $V_d \triangleq \sup_t\norm{\dot p_d(t)}$ and $\Omega_d \triangleq \sup_t|\dot\psi_d(t)|$.
\end{assumption}

Given smooth reference trajectories $p_d(t)$ and $\psi_d(t)$, with the desired heading either constant or tangent to the path, our objective is to confine the position error within a prescribed bound $\rho(t) \ge \rho_\infty > 0$,
\begin{equation}\label{eq:objective}
\norm{e(t)} < \rho(t)\ \ \forall t \ge 0, \qquad e \triangleq p_d - p,
\end{equation}
while maintaining a small heading error. To accommodate the initial tracking transient associated with the locomotion response, we choose a nominal bound with zero initial decay rate,
\begin{equation}\label{eq:rho}
\rho(t) = \rho_\infty + (\rho_0 - \rho_\infty)(1 + \lambda t)\, e^{-\lambda t},
\end{equation}
where $\rho_0 \ge \rho_\infty$ and $\lambda > 0$. This bound decreases monotonically toward $\rho_\infty$, satisfies $\rho_\infty \le \rho(t) \le \rho_0$, and has a bounded relative decay rate $\Gamma \triangleq \sup_t \frac{|\dot\rho(t)|}{\rho(t)}$.

Enforcing this bound becomes more challenging in the presence of an effective delay $\tau$ between the commanded velocity and the resulting motion, which is not explicitly represented in \eqref{eq:model}. This delay arises from both wireless communication and the gait itself, as changes in body velocity occur primarily at footfalls. These considerations lead to the following control problem.

\begin{problem}[Delay-robust tracking within a prescribed bound]\label{prob:main}
Consider the model \eqref{eq:model} under Assumption~\ref{ass:dist}, subject to the input limits and with odometry as the only source of feedback. Design a body-velocity control law, without access to the underlying locomotion controller, such that
\begin{enumerate}
\item Under nominal tracking conditions, the position error satisfies \eqref{eq:objective} with the nominal bound \eqref{eq:rho}, while the heading error remains small.
\item In the presence of input delays, the feedback gain remains bounded and the position error converges exponentially to a neighborhood of the origin for delays below an explicit margin.
\end{enumerate}
\end{problem}

% ===========================================================================
\section{Controller and Observer}\label{sec:control}
\begin{figure}[t]
\centering
\begin{tikzpicture}[x=1cm, y=1cm, font=\scriptsize, >={Stealth[length=1.6mm, width=1.2mm]},
  sig/.style={->, line width=0.6pt, draw=black!75},
  blk/.style={draw, line width=0.6pt, rounded corners=2pt, minimum height=8.5mm, align=center, inner sep=2pt},
  ctl/.style={blk, fill=blue!10, draw=blue!65!black},
  obs/.style={blk, fill=blue!4, draw=blue!45},
  lim/.style={blk, fill=lawblf!7, draw=lawblf!70!black},
  saf/.style={blk, fill=lawblf!18, draw=lawblf!85!black},
  pla/.style={blk, fill=black!7, draw=black!60},
  lbl/.style={inner sep=1pt}]
\node[ctl, minimum width=16mm] (ctl) at (2.15, 0) {BLF law \eqref{eq:blf}\\Adaptive $\rho$ \eqref{eq:widening}};
\node[lim, minimum width=11mm] (rl) at (4.0, 0) {Rate\\limiter};
\node[saf, minimum width=11mm] (saf) at (5.7, 0) {Safety\\layer$^\dagger$};
\newcommand{\plantbox}{\begin{tabular}{@{}c@{}}\includegraphics[height=5.2mm]{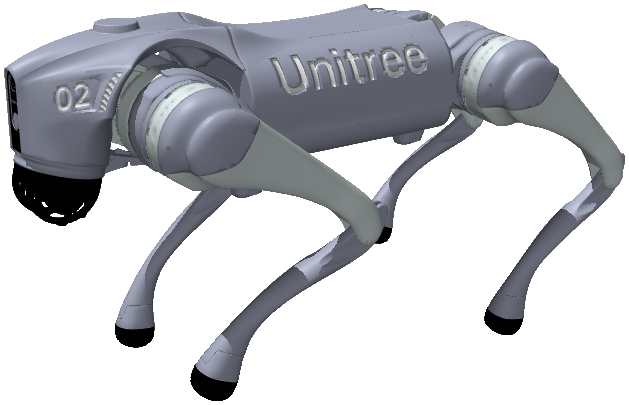}\\[-0.3mm]Adapter\\\texttt{step}$(u)\to z$\end{tabular}}
\foreach \d in {2.4pt, 1.2pt} \node[pla, minimum width=17mm, fill=black!4] at ($(7.6, 0)+(\d, \d)$) {\phantom{\plantbox}};
\node[pla, minimum width=17mm] (ad) at (7.6, 0) {\plantbox};
\node[obs, minimum width=15mm] (obs) at (4.4, -1.45) {EHGO \eqref{eq:ehgo}};
\draw[sig] (0, 0) -- node[lbl, above] {$p_d, \psi_d$} (ctl.west);
\draw[sig] (ctl.east) -- node[lbl, above] {$u$} (rl.west);
\draw[sig] (rl.east) -- (saf.west);
\draw[sig] (saf.east) -- (ad.west);
\coordinate (tap) at (4.85, 0);
\fill[black!75] (tap) circle (1.1pt);
\draw[sig] (tap) -- node[lbl, right, pos=0.68] {Applied $u$} (tap |- obs.north);
\draw[sig] ($(ad.east)+(2.4pt, 0)$) -- ++(0.2, 0) |- (1.75, -2.45) -- (1.75, 0 |- ctl.south) node[lbl, pos=0.12, left] {$z$};
\node[lbl, above] at (3.2, -2.45) {Measured pose $z$};
\coordinate (zb) at (6.25, -2.45);
\fill[black!75] (zb) circle (1.1pt);
\draw[sig] (zb) |- node[lbl, above, pos=0.75] {$z$} (obs.east);
\draw[sig] (obs.west) -| node[lbl, above, pos=0.3] {$\hat\sigma$} (2.55, 0 |- ctl.south);
\node[anchor=north, align=center, text=black!70] at (4.35, -2.6) {Adapter: Kinematic $\mid$ First order $\mid$ MuJoCo + RL policy $\mid$ Real Go2 (WebRTC)};
\end{tikzpicture}
\caption{Closed-loop control architecture. The BLF-based controller generates velocity commands from the reference, the measured pose $z$, and the EHGO disturbance estimate $\hat\sigma$. Four interchangeable plant adapters provide a common implementation across simulation, emulation, and hardware (Section~\ref{sec:architecture}). $^\dagger$The safety layer is mandatory for the real robot and its emulator and uses the loop's limits, leaving the command unchanged during normal operation.}
\label{fig:architecture}
\end{figure}

The proposed control architecture, shown in Fig.~\ref{fig:architecture}, combines a BLF-based tracking law with an EHGO. The former enforces the tracking error bound, while the latter provides an estimate $\hat\sigma$ of the lumped disturbance for compensation. We first develop these two components separately and then analyze their interaction in closed loop, considering the nominal bound \eqref{eq:rho} before introducing its adaptive counterpart.

\subsection{Normalized BLF law}\label{sec:blf}
To incorporate the prescribed bound into the controller design, we introduce the normalized position error $\xi \triangleq \frac{e}{\rho}$, so that the tracking objective \eqref{eq:objective} becomes $\norm{\xi(t)}<1$. We also define the heading error as $e_\psi \triangleq \wrap(\psi_d-\psi)$. From \eqref{eq:model}, the error dynamics are given by
\begin{equation}\label{eq:errdyn}
\dot e = \dot p_d - R(\psi)u_{xy} - \sigma_{xy},\quad
\dot\xi = \frac{\dot e}{\rho} - \frac{\dot\rho}{\rho}\,\xi,\quad
\dot e_\psi = \dot\psi_d - \omega_z - \sigma_\psi .
\end{equation}
The control law accounts for the reference velocity, compensates for the estimated disturbance $\hat\sigma$ and the variation of the prescribed bound, and introduces a nonlinear feedback term whose gain increases as $\norm{\xi}$ approaches unity.

\begin{lemma}[BLF law and bound preservation]\label{lem:blf}
Consider the model \eqref{eq:model}, a $C^1$ bound $\rho(t)\ge\rho_\infty>0$, and the position and heading control laws
\begin{align}
R(\psi)\, u_{xy} &= \dot p_d - \hat\sigma_{xy} + \Big(\frac{k}{1-\norm{\xi}^2} - \frac{\dot\rho}{\rho}\Big) e, \label{eq:blf}\\
\omega_z &= \dot\psi_d - \hat\sigma_\psi + k_\psi\, e_\psi, \label{eq:heading}
\end{align}
where $k,k_\psi>0$ (s$^{-1}$) and $\hat\sigma$ is an estimate of $\sigma$. Assume that the commands are not saturated and that the estimation error $\tilde\sigma\triangleq\sigma-\hat\sigma$ satisfies $\norm{\tilde\sigma_{xy}(t)}\le\delta$ for all $t\ge0$. If $\norm{\xi(0)}<1$, then
\[
\norm{\xi(t)} \le \max\{\norm{\xi(0)},\,\xi^\ast\}<1 \quad \forall t\ge0,
\]
where $\xi^\ast\in[0,1)$ is the unique solution of $\frac{k\xi^\ast}{1-\xi^{\ast2}}=\frac{\delta}{\rho_\infty}$. Consequently, $\norm{e(t)}<\rho(t)$ for all $t\ge0$. If $\delta=0$, the normalized error converges exponentially to the origin with a decay rate of at least $k$. The heading error dynamics are given by $\dot e_\psi=-k_\psi e_\psi-\tilde\sigma_\psi$ for $|e_\psi|<\pi$ and are input-to-state stable with respect to $\tilde\sigma_\psi$ within this angular domain.
\end{lemma}
\begin{proof}
Substituting \eqref{eq:blf} into \eqref{eq:errdyn} yields $\dot e = -\big(\frac{k}{1-\norm{\xi}^2} - \frac{\dot\rho}{\rho}\big)e - \tilde\sigma_{xy}$. The terms involving $\dot\rho$ cancel in the normalized error dynamics, giving $\dot\xi = -\frac{k\,\xi}{1-\norm{\xi}^2} - \frac{\tilde\sigma_{xy}}{\rho}$. Consider the normalized logarithmic barrier function \cite{tee2009blf,tee2011timevarying}, which grows unbounded as $\norm{\xi}\to1$. Under exact disturbance estimation, its derivative satisfies
\[
V = \frac12\ln\frac{1}{1-\norm{\xi}^2},\qquad \dot V = \frac{\xi^\top\dot\xi}{1-\norm{\xi}^2} = -\frac{k\norm{\xi}^2}{(1-\norm{\xi}^2)^2}\le0.
\]
For a bounded estimation error, we have
\[
\frac{d}{dt}\frac{\norm{\xi}^2}{2} \le -\norm{\xi}\Big(\frac{k\norm{\xi}}{1-\norm{\xi}^2} - \frac{\delta}{\rho_\infty}\Big).
\]
The right-hand side is negative whenever $\norm{\xi}>\xi^\ast$. Consequently, $\norm{\xi(t)}\le\max\{\norm{\xi(0)},\xi^\ast\}<1$, so the normalized error remains in a compact subset of the open unit ball and the solution is defined for all $t\ge0$. In particular, when $\delta=0$, the preceding inequality reduces to $\frac{d}{dt}\frac{\norm{\xi}^2}{2} \le -k\norm{\xi}^2$, which establishes exponential convergence with decay rate at least $k$. Finally, substituting \eqref{eq:heading} into \eqref{eq:errdyn} yields the heading error dynamics, which are input-to-state stable with respect to $\tilde\sigma_\psi$ while $|e_\psi|<\pi$.
\end{proof}

\begin{remark}[Motivation for disturbance estimation]\label{rem:whyobs}
Lemma~\ref{lem:blf} holds for any bounded estimation error, including the case $\hat\sigma = 0$, for which $\delta = M_0$. Under the assumptions of the lemma, the barrier alone can preserve the error bound without disturbance estimation. However, the resulting error bound $\xi^\ast\rho$ approaches the prescribed boundary as $\frac{M_0}{k\rho_\infty}$ increases, leading to a potentially large feedback gain $\frac{k}{1-\xi^{\ast2}}$. On a quadruped robot, the lumped disturbance can be substantial due to velocity-dependent channel gain errors, deadband, and drift. Keeping $\xi^\ast$ small would require $k\gg\frac{M_0}{\rho_\infty}$, which may be incompatible with the input limits and gait-induced delay (Section~\ref{sec:adaptive}). Compensating for the estimated disturbance in \eqref{eq:blf} replaces $M_0$ by the estimation error bound, thereby reducing the feedback effort required from the barrier controller.
\end{remark}

\subsection{Extended high-gain observer}\label{sec:ehgo}
To estimate the lumped disturbance in \eqref{eq:model}, we exploit its bounded rate of change (Assumption~\ref{ass:dist}) and augment the model with $\sigma_i$ as an additional state along each axis. The resulting augmented states are observable from the pose measurements $z$. The observer follows the structure of \eqref{eq:model}, with estimates $\hat x = [\hat p^\top, \hat\psi]^\top$ and $\hat\sigma$. Both estimates are corrected through the innovation $\tilde z \triangleq z - \hat x$, with its angular component wrapped, using gains $\frac{\alpha_1}{\varepsilon}$ and $\frac{\alpha_2}{\varepsilon^2}$, respectively, where $\varepsilon>0$ determines the observer bandwidth.

\begin{lemma}[Extended high-gain observer]\label{lem:obs}
Consider \eqref{eq:model} under Assumption~\ref{ass:dist}, with $z=x$, and the EHGO
\begin{equation}\label{eq:ehgo}
\begin{aligned}
\dot{\hat x} &= \big[(R(\hat\psi)u_{xy}(t-\hat d))^\top,\ \omega_z(t-\hat d)\big]^\top + \hat\sigma + \tfrac{\alpha_1}{\varepsilon}\tilde z,\\
\dot{\hat\sigma} &= \tfrac{\alpha_2}{\varepsilon^2}\tilde z,
\end{aligned}
\end{equation}
where $s^2+\alpha_1 s+\alpha_2$ is Hurwitz and $\hat d\ge0$ is the nominal delay. The observer is initialized as $\hat x(0)=z(0)$ and $\hat\sigma(0)=0$.

Let $\hat d=0$ and define $\bar M_i \triangleq \sqrt{M_i^2+M_{i,\psi}^2}$, $i\in\{0,1\}$. Let $P=P^\top>0$ be the solution of $PA+A^\top P=-I$, with $A=I_3\otimes \left[\begin{smallmatrix}-\alpha_1 & 1\\ -\alpha_2 & 0\end{smallmatrix}\right]$, and denote the minimum and maximum eigenvalues of $P$ by $\lambda_{\min}$ and $\lambda_{\max}$, respectively. Define $\varepsilon_0=\frac{1}{4\lambda_{\max}\bar u}$. Then, for any $\varepsilon\in(0,\varepsilon_0]$ satisfying $\varepsilon(k_1\bar M_0+\varepsilon k_2\bar M_1)<\pi$ and any input satisfying $\norm{u_{xy}(t)}\le\bar u$, regardless of how it is generated, the estimation errors $\tilde x\triangleq x-\hat x$ and $\tilde\sigma=\sigma-\hat\sigma$ satisfy
\begin{equation}\label{eq:obsbound}
\begin{aligned}
\norm{\tilde\sigma(t)} &\le \delta_\varepsilon(t), \qquad \norm{\tilde x(t)} \le \varepsilon\,\delta_\varepsilon(t) \qquad \forall t\ge0,\\
\delta_\varepsilon(t) &\triangleq k_1\bar M_0\,e^{-\frac{at}{\varepsilon}} +\varepsilon k_2\bar M_1,
\end{aligned}
\end{equation}
where $a=\frac{1}{4\lambda_{\max}}$, $k_1=\sqrt{\frac{\lambda_{\max}}{\lambda_{\min}}}$, and $k_2=\frac{4\lambda_{\max}^2}{\lambda_{\min}}$. If the disturbance estimate is saturated componentwise within intervals containing the corresponding $\sigma_i$, the first bound also holds for $\sigma-\sat(\hat\sigma)$. Consequently, $\tilde\sigma$ is uniformly ultimately bounded and approaches a ball of radius $\varepsilon k_2\bar M_1$ at an exponential rate of at least $\frac{a}{\varepsilon}$. The radius decreases with $\varepsilon$, and exponential convergence to the origin is recovered for constant disturbances.
\end{lemma}
\begin{proof}
With $z=x$ and $\hat d=0$, the estimation errors satisfy
\begin{equation}\label{eq:obserr}
\begin{aligned}
\dot{\tilde x} &= -\tfrac{\alpha_1}{\varepsilon}\tilde x + \tilde\sigma + \Delta, \qquad \dot{\tilde\sigma} = -\tfrac{\alpha_2}{\varepsilon^2}\tilde x + \dot\sigma,\\
\Delta &\triangleq \big[\big((R(\psi)-R(\hat\psi))u_{xy}\big)^\top,\ 0\big]^\top.
\end{aligned}
\end{equation}
The nominal error dynamics are linear and decoupled across axes, with characteristic polynomial $\varepsilon^2s^2+\alpha_1\varepsilon s+\alpha_2$. The term $\Delta$ introduces a coupling that vanishes with the heading estimation error $\tilde\psi$. Introducing the scaled errors $\eta=(\frac{\tilde x_i}{\varepsilon},\tilde\sigma_i)_{i\in\{x,y,\psi\}}$, we rewrite \eqref{eq:obserr} as
\[
\varepsilon\dot\eta = A\eta + \varepsilon B\dot\sigma + B_1\Delta,
\]
where $B$ and $B_1$ select the second and first components of each axis, respectively. Since $\norm{R(\psi)-R(\hat\psi)} = 2|\sin\frac{\tilde\psi}{2}| \le |\tilde\psi| = \varepsilon|\eta_{\psi,1}|$, the coupling term satisfies $\norm{\Delta}\le\varepsilon\bar u\norm{\eta}$. Consider the Lyapunov function $W=\eta^\top P\eta$, whose derivative satisfies
\[
\begin{aligned}
\varepsilon\dot W &\le -\norm{\eta}^2 + 2\varepsilon\lambda_{\max}\bar M_1\norm{\eta} + 2\varepsilon\lambda_{\max}\bar u\norm{\eta}^2\\
&\le -\tfrac12\norm{\eta}^2 + 2\varepsilon\lambda_{\max}\bar M_1\norm{\eta},
\end{aligned}
\]
where the last inequality follows from $\varepsilon\le\varepsilon_0$. Defining $\zeta=\sqrt{W}$ and using the eigenvalue bounds on $P$ yields $D^+\zeta\le -\frac{\zeta}{4\varepsilon\lambda_{\max}} + \frac{\lambda_{\max}\bar M_1}{\sqrt{\lambda_{\min}}}$ and, by the comparison principle, $\zeta(t)\le\zeta(0)e^{-\frac{at}{\varepsilon}} + \frac{4\varepsilon\lambda_{\max}^2\bar M_1}{\sqrt{\lambda_{\min}}}$. The initialization ensures that $\tilde x(0)=0$ and hence $\norm{\eta(0)}=\norm{\sigma(0)}\le\bar M_0$. Using $\norm{\eta}\le\frac{\zeta}{\sqrt{\lambda_{\min}}}$ and $\zeta(0)\le\sqrt{\lambda_{\max}}\bar M_0$, we obtain $\norm{\eta(t)}\le\delta_\varepsilon(t)$. The bounds in \eqref{eq:obsbound} then follow from $\norm{\tilde\sigma}\le\norm{\eta}$ and $\norm{\tilde x}\le\varepsilon\norm{\eta}$.

Since the heading innovation is wrapped, the preceding analysis holds until the first time $t^\ast$, if any, at which $|\tilde\psi|=\pi$. However, the estimation error bound ensures that $|\tilde\psi(t)|\le \varepsilon(k_1\bar M_0+\varepsilon k_2\bar M_1)<\pi$ for $t\in[0,t^\ast]$, contradicting $|\tilde\psi(t^\ast)|=\pi$. Thus, no such $t^\ast$ exists, and the bounds hold for all $t\ge0$. Finally, componentwise saturation onto intervals containing the corresponding $\sigma_i$ is nonexpansive, so the disturbance estimation error bound remains valid after saturation.
\end{proof}

\subsection{Closed-loop guarantee with the observer}\label{sec:closedloop}
Combining Lemmas~\ref{lem:blf} and~\ref{lem:obs} involves a circular dependence: the BLF requires a bounded estimation error and unsaturated commands, while the EHGO requires bounded control inputs. Saturating the command at $\bar u$ resolves this dependence, as in the treatment of peaking in high-gain observers \cite{khalil2014hgo}. After the observer transient, sufficient control authority is required to preserve the error bound without saturation. We establish these conditions for the closed loop formed by \eqref{eq:model}, the saturated law \eqref{eq:blf}, and the EHGO \eqref{eq:ehgo} with $\hat d=0$. The effect of locomotion delay is discussed in Remark~\ref{rem:window}.

\begin{theorem}[Closed loop with the observer]\label{thm:closed}
Consider the model \eqref{eq:model} under Assumption~\ref{ass:dist}, with the nominal bound \eqref{eq:rho} and the EHGO of Lemma~\ref{lem:obs}, where $z=x$ and $\hat d=0$. Assume that the control commands \eqref{eq:blf} and \eqref{eq:heading} are saturated at limits $\bar u$ and $\bar\omega$, respectively, satisfying, for some $\bar s\in(0,1)$, $\bar\theta\in(0,\pi)$, and $\mu>0$,
\begin{equation}\label{eq:feas2}
\begin{aligned}
\bar u &\ge \norm{\dot p_d(t)} + M_0 + \mu + \Big(\frac{k}{1-\bar s^2} + \frac{|\dot\rho(t)|}{\rho(t)}\Big)\bar s\,\rho(t),\\
\bar\omega &\ge \Omega_d + M_{0,\psi} + \mu + k_\psi\,\bar\theta, \qquad \forall t\ge0.
\end{aligned}
\end{equation}
If $\norm{\xi(0)}\le s_0<\bar s$ and $|e_\psi(0)|\le\theta_0<\bar\theta$, then there exists $\varepsilon^\ast\in(0,\varepsilon_0]$ such that, for every $\varepsilon\in(0,\varepsilon^\ast]$, the following properties hold:
\begin{enumerate}
\item The tracking errors satisfy $\norm{\xi(t)}<\bar s$ and $|e_\psi(t)|<\bar\theta$ for all $t\ge0$. In particular, $\norm{e(t)}<\bar s\,\rho(t)<\rho(t)$.
\item The input saturations remain inactive for $t\ge T_\varepsilon$, where $T_\varepsilon\triangleq \max\{0,\frac{\varepsilon}{a}\ln\frac{2k_1\bar M_0}{\mu}\}$ ($T_\varepsilon=0$ if $\bar M_0=0$), with $T_\varepsilon\to0$ as $\varepsilon\to0$.
\item The tracking errors satisfy the ultimate bounds
\[
\limsup_{t\to\infty}\norm{e(t)} \le \frac{\varepsilon k_2\bar M_1}{k},\ \ \limsup_{t\to\infty}|e_\psi(t)| \le \frac{\varepsilon k_2\bar M_1}{k_\psi}.
\]
\end{enumerate}
\end{theorem}
\begin{proof}
We first consider the observer transient. Choose $\varepsilon$ such that $\varepsilon k_2\bar M_1\le\frac{\mu}{2}$. By Lemma~\ref{lem:obs}, which requires only $\norm{u_{xy}}\le\bar u$, the estimation error satisfies $\norm{\tilde\sigma(t)}\le\mu$ for $t\ge T_\varepsilon$. During $[0,T_\varepsilon]$, the input limits ensure that $\norm{\dot e}\le V_d+\bar u+M_0$ and $|\dot e_\psi|\le\Omega_d+\bar\omega+M_{0,\psi}$. From the normalized error dynamics $\dot\xi=\frac{\dot e}{\rho}-\frac{\dot\rho}{\rho}\xi$, we obtain, while $\norm{\xi}\le1$ and $|e_\psi|<\pi$,
\[
\norm{\xi(t)}\le s_0+L_\xi T_\varepsilon,\quad |e_\psi(t)|\le\theta_0+L_\psi T_\varepsilon, \qquad t\in[0,T_\varepsilon],
\]
where $L_\xi=\frac{V_d+\bar u+M_0}{\rho_\infty}+\Gamma$ and $L_\psi=\Omega_d+\bar\omega+M_{0,\psi}$. Since $T_\varepsilon\to0$, a sufficiently small $\varepsilon$ ensures that these estimates remain valid throughout the transient and that $\norm{\xi(T_\varepsilon)}\le s_m\triangleq\frac{s_0+\bar s}{2}$ and $|e_\psi(T_\varepsilon)|\le \theta_m\triangleq\frac{\theta_0+\bar\theta}{2}$.

After the transient, that is, for $t\ge T_\varepsilon$, the disturbance estimates satisfy $\norm{\hat\sigma_{xy}}\le M_0+\mu$ and $|\hat\sigma_\psi|\le M_{0,\psi}+\mu$. While $\norm{\xi}\le\bar s$, we have $\norm{e}\le\bar s\rho$, and the feasibility condition \eqref{eq:feas2} ensures that the command \eqref{eq:blf} remains unsaturated. As in the proof of Lemma~\ref{lem:blf}, the normalized error dynamics reduce to $\dot\xi=-\frac{k\xi}{1-\norm{\xi}^2} -\frac{\tilde\sigma_{xy}}{\rho}$, yielding $D^+\norm{\xi}\le-k\norm{\xi} +\frac{\delta_\varepsilon(t)}{\rho_\infty}$, where $\delta_\varepsilon$ is given by \eqref{eq:obsbound}. By the comparison principle, using $k_1\bar M_0e^{-\frac{aT_\varepsilon}{\varepsilon}}\le\frac{\mu}{2}$ and $\varepsilon\le\frac{a}{2k}$, we obtain
\[
\begin{aligned}
\norm{\xi(t)} &\le s_m+\frac{1}{\rho_\infty} \int_{T_\varepsilon}^t e^{-k(t-\vartheta)}\delta_\varepsilon(\vartheta)\,d\vartheta\\
&\le s_m+\frac{\varepsilon}{\rho_\infty} \Big(\frac{\mu}{a}+\frac{k_2\bar M_1}{k}\Big).
\end{aligned}
\]
For sufficiently small $\varepsilon$, the right-hand side is strictly below $\bar s$. By continuation, $\norm{\xi}$ never reaches $\bar s$, and the unsaturated dynamics remain valid for all $t\ge T_\varepsilon$. An analogous argument applies to the heading error. While $|e_\psi|<\bar\theta<\pi$, condition \eqref{eq:feas2} ensures that the heading command remains unsaturated, so that $\dot e_\psi=-k_\psi e_\psi-\tilde\sigma_\psi$. For $\varepsilon\le\frac{a}{2k_\psi}$, comparison yields $|e_\psi(t)|\le\theta_m+ \varepsilon\big(\frac{\mu}{a} +\frac{k_2\bar M_1}{k_\psi}\big)<\bar\theta$, where the last inequality holds for sufficiently small $\varepsilon$. This establishes items 1) and 2). Finally, since $\delta_\varepsilon(t)\to\varepsilon k_2\bar M_1$ and $\rho(t)\to\rho_\infty$, the comparison inequality gives $\limsup_{t\to\infty}\norm{\xi(t)} \le\frac{\varepsilon k_2\bar M_1}{k\rho_\infty}$, and hence $\limsup_{t\to\infty}\norm{e(t)} \le\frac{\varepsilon k_2\bar M_1}{k}$. The ultimate bound on the heading error follows analogously, establishing item 3). The threshold $\varepsilon^\ast$ is the minimum of the finitely many upper bounds on $\varepsilon$ imposed above.
\end{proof}

\begin{remark}[Gait delay and observer bandwidth]\label{rem:window}
Although Theorem~\ref{thm:closed} favors a fast observer, the achievable observer bandwidth is limited by the locomotion response $G(s)$, which includes delay, lag, and gain. With nominal delay $\hat d$, the EHGO estimates a disturbance that includes the command-dependent mismatch $(G(s)-e^{-s\hat d})u$. Linearizing the closed loop along a straight path with constant $R$ and $\rho$ and small $\norm{\xi}$ yields the characteristic equation
\begin{equation}\label{eq:charloop}
1 + k\,\frac{G(s)}{s} + H_\varepsilon(s)\big(G(s)-e^{-s\hat d}\big) = 0,
\end{equation}
where $H_\varepsilon(s)= \frac{\alpha_2}{\varepsilon^2s^2+\alpha_1\varepsilon s+\alpha_2}$ is the transfer function from the disturbance to its estimate. As $\varepsilon\to0$, $H_\varepsilon$ approaches unity over a wider frequency range, potentially destabilizing the closed loop through the model mismatch. Choosing $\hat d$ close to the effective delay can mitigate this effect. Observer tuning therefore involves a trade-off between estimation accuracy and delay robustness.
\end{remark}

\subsection{Adaptive bound and robustness to delay}\label{sec:adaptive}
Although Lemma~\ref{lem:blf} and Theorem~\ref{thm:closed} establish prescribed-bound tracking, the barrier gain $\frac{k}{1-\norm{\xi}^2}$ grows unbounded as $\norm{\xi}\to1$. Disturbances that violate the feasibility condition \eqref{eq:feas2} can drive the error toward the boundary, where large feedback gains compromise robustness to input delays. To overcome this limitation, we retain the barrier law but allow the error bound to expand when necessary and gradually recover its nominal value, keeping the feedback gain bounded.

Let $\rho_n(t)$ denote the nominal bound \eqref{eq:rho}, $s_1\in(0,1)$ the prescribed limit on the normalized error, and $\lambda_w>0$ the recovery rate. We define the adaptive bound as $\rho=\rho_n+w$, where
\begin{equation}\label{eq:widening}
w(t) = \max\Big\{0,\ \sup_{0\le\vartheta\le t} e^{-\lambda_w(t-\vartheta)}\Big(\frac{\norm{e(\vartheta)}}{s_1} - \rho_n(\vartheta)\Big)\Big\}.
\end{equation}
This is the smallest nonnegative function that decays no faster than exponentially at rate $\lambda_w$ and ensures $\norm{e}\le s_1\rho$. To avoid differentiating the adaptive bound during its expansion, we retain \eqref{eq:blf} with $\xi=\frac{e}{\rho}$ and replace $\dot\rho$ by $\dot\rho_n-\lambda_w w$. The resulting position feedback gain is
\begin{equation}\label{eq:gain}
\gamma(t) = \frac{k}{1-\norm{\xi}^2} + \frac{\lambda_w w - \dot\rho_n}{\rho}.
\end{equation}
Whenever $\norm{e}<s_1\rho_n$, the widening term $w$ decays exponentially, allowing the controller to recover its nominal form \eqref{eq:blf}. The following proposition establishes the properties of the adaptive bound and its feedback gain.

\begin{proposition}[Adaptive bound and gain boundedness]\label{prop:adapt}
For any plant generating a continuous tracking error $e$, the widening mechanism \eqref{eq:widening} satisfies the following properties:
\begin{enumerate}
\item The normalized error and the adaptive bound satisfy $\norm{\xi(t)}\le s_1<1$ and $\rho_n(t)\le\rho(t)$ for all $t\ge0$.
\item The feedback gain \eqref{eq:gain} satisfies $k\le\gamma(t)\le\bar g$, where $\bar g\triangleq\frac{k}{1-s_1^2} +\max\{\lambda_w,\Gamma\}$, with $\Gamma$ defined for the nominal bound $\rho_n$.
\item If $\norm{e(t)}\le E$ for all $t\ge t_1$, then $w(t)\le\max\{w(t_1)e^{-\lambda_w(t-t_1)},\ \frac{E}{s_1}-\rho_\infty\}$ for $t\ge t_1$. In particular, if $E\le s_1\rho_\infty$, the adaptive bound recovers its nominal value exponentially, with $\rho(t)-\rho_n(t)\le w(t_1)e^{-\lambda_w(t-t_1)}$.
\end{enumerate}
\end{proposition}
\begin{proof}
1) Evaluating \eqref{eq:widening} at $\vartheta=t$ gives $w(t)\ge\frac{\norm{e(t)}}{s_1}-\rho_n(t)$, and hence $\norm{e(t)}\le s_1\rho(t)$. Moreover, $w(t)\ge0$ implies $\rho(t)\ge\rho_n(t)$. 2) By item 1), $k\le\frac{k}{1-\norm{\xi}^2}\le\frac{k}{1-s_1^2}$. Since $\rho=\rho_n+w$, the second term of \eqref{eq:gain} can be written as $\frac{w\,\lambda_w + \rho_n(-\frac{\dot\rho_n}{\rho_n})}{w+\rho_n}$. This is a convex combination of $\lambda_w$ and $-\frac{\dot\rho_n}{\rho_n}\in[0,\Gamma]$, which establishes the desired gain bounds. 3) Splitting the supremum in \eqref{eq:widening} at $t_1$, the contribution over $[0,t_1]$ is bounded above by $w(t_1)e^{-\lambda_w(t-t_1)}$. Over $[t_1,t]$, each exponentially weighted term is bounded above by $\max\{0,\frac{E}{s_1}-\rho_\infty\}$. Combining these bounds gives the stated inequality. If $E\le s_1\rho_\infty$, only the exponentially decaying term remains, establishing the recovery of the nominal bound.
\end{proof}

Although item 1) of Proposition~\ref{prop:adapt} holds by construction, it does not guarantee tracking performance, since the adaptive bound may grow indefinitely. The key property is the bounded feedback gain established in item 2), which enables the analysis of delay robustness. To this end, we incorporate the input delay $\tau\in[0,\bar\tau]$ into \eqref{eq:model},
\begin{equation}\label{eq:delaymodel}
\dot p(t) = R(\psi(t))\,u_{xy}(t-\tau) + \sigma_{xy}(t),
\end{equation}
where $\sigma_{xy}$ accounts for the remaining uncertainties. The control law is expressed as $u_{xy}=R(\psi)^\top v$, with $v=\dot p_d-\hat\sigma_{xy}+\gamma e$. The following theorem establishes an explicit delay margin and conditions for the recovery of the nominal bound.

\begin{theorem}[Main result: delay robustness of the adaptive bound]\label{thm:delay}
Consider the model \eqref{eq:delaymodel} with the adaptive bound \eqref{eq:widening} and feedback gain \eqref{eq:gain}. Assume that, for all $t\ge t_0$, the control command remains unsaturated, $\norm{v(t)}\le\bar u$, the heading variation satisfies $|\psi(t)-\psi(t-\tau)|\le\bar\Omega\tau$, and $\norm{\hat\sigma_{xy}(t-\tau)-\sigma_{xy}(t)}\le\mu_\tau$. Let $A_d\triangleq\sup_t\norm{\ddot p_d(t)}<\infty$ and $\bar\phi=\bar\tau(A_d+\bar\Omega\bar u)+\mu_\tau$. If
\begin{equation}\label{eq:delaymargin}
\bar g^2\,\bar\tau < k,
\end{equation}
then, for all $t\ge t_0+2\bar\tau$,
\[
\norm{e(t)} \le \bar e_0\, e^{-\beta(t-t_0-2\bar\tau)} + \frac{(1+\bar g\bar\tau)\,\bar\phi}{k-\bar g^2\bar\tau},
\]
where $\bar e_0=\max_{t\in[t_0,t_0+2\bar\tau]}\norm{e(t)}$ and $\beta>0$ is the unique solution of $\beta=k-\bar g^2\bar\tau\,e^{2\beta\bar\tau}$. Moreover, $\norm{\xi(t)}\le s_1$ for all $t\ge0$. If the ultimate error bound is strictly below $s_1\rho_\infty$, the adaptive bound $\rho$ returns exponentially to its nominal value $\rho_n$.
\end{theorem}
\begin{proof}
Define $Q(t)=R(\psi(t))R(\psi(t-\tau))^\top =R(\psi(t)-\psi(t-\tau))$. Substituting the control law into \eqref{eq:delaymodel} yields
\[
\dot e(t) = -\gamma(t-\tau)\,e(t-\tau) + \phi(t),
\]
where $\phi(t)=\dot p_d(t)-\dot p_d(t-\tau) +\hat\sigma_{xy}(t-\tau)-\sigma_{xy}(t)-(Q(t)-I)v(t-\tau)$. Since $\norm{Q(t)-I}\le|\psi(t)-\psi(t-\tau)| \le\bar\Omega\tau$ and $\norm{v(t-\tau)}\le\bar u$, we have $\norm{\phi(t)}\le\bar\phi$ for $t\ge t_0+\bar\tau$. Using $e(t-\tau)=e(t)-\int_{t-\tau}^{t}\dot e(\vartheta)\,d\vartheta$, the error dynamics become
\[
\dot e(t) = -\gamma(t-\tau)e(t) + \gamma(t-\tau)\!\int_{t-\tau}^{t}\!\dot e(\vartheta)\,d\vartheta + \phi(t).
\]
By Proposition~\ref{prop:adapt}, $k\le\gamma\le\bar g$, and hence $\norm{\dot e(\vartheta)} \le\bar g\norm{e(\vartheta-\tau)}+\bar\phi$ for $\vartheta\ge t_0+\bar\tau$. Therefore, $V=\norm{e}$ satisfies, for $t\ge t_0+2\bar\tau$,
\[
D^+V(t) \le -k\,V(t) + \bar g^2\bar\tau\!\sup_{\theta\in[t-2\bar\tau,\,t]}\!V(\theta) + (1+\bar g\bar\tau)\bar\phi .
\]
Under condition \eqref{eq:delaymargin}, Halanay's inequality \cite{halanay1966,fridman2014}, applied to $\max\{V(t)- \frac{(1+\bar g\bar\tau)\bar\phi}{k-\bar g^2\bar\tau},\,0\}$, yields the stated exponential estimate, with decay rate $\beta$ determined by $\beta=k-\bar g^2\bar\tau e^{2\beta\bar\tau}$. The normalized error bound follows directly from item 1) of Proposition~\ref{prop:adapt}. If the ultimate error bound is strictly below $s_1\rho_\infty$, the error eventually remains below this threshold, and item 3) of Proposition~\ref{prop:adapt} establishes exponential recovery of the nominal bound.
\end{proof}

The estimation condition in Theorem~\ref{thm:delay} can be related to the EHGO error bound. If $\norm{\tilde\sigma_{xy}}\le\delta$, Assumption~\ref{ass:dist} allows us to choose $\mu_\tau=\delta+M_1\bar\tau$. When the nominal observer delay matches the plant delay, $\hat d=\tau$, the analysis of Lemma~\ref{lem:obs} applies to \eqref{eq:delaymodel}, with the estimation error bounded by \eqref{eq:obsbound}. Otherwise, the mismatch $R(\psi)\big(u_{xy}(t-\tau)-u_{xy}(t-\hat d)\big)$ introduces an additional command-dependent disturbance (Remark~\ref{rem:window}), and the estimation error bound $\delta$ is generally not known a priori. The following corollary extends the delay-robustness result to uncertain channel gains and time-varying delays.

\begin{corollary}[Channel gains and time-varying delays]\label{cor:gains}
Consider the model $\dot p=R(\psi)K u_{xy}(t-\tau(t))+\sigma_{xy}$, where $\tau(t)\in[0,\bar\tau]$ and $K$ is a diagonal body-frame gain matrix with entries in $[K_{\min},K_{\max}]$, with $K_{\min}>0$. Assume that the remaining hypotheses of Theorem~\ref{thm:delay} hold and that $\norm{\hat\sigma_{xy}(t)}\le\bar\sigma$. If $\bar g^2K_{\max}^2\bar\tau<K_{\min}k$, the exponential estimate of Theorem~\ref{thm:delay} holds with $k$, $\bar g^2\bar\tau$, and $(1+\bar g\bar\tau)\bar\phi$ replaced by $K_{\min}k$, $\bar g^2K_{\max}^2\bar\tau$, and $(1+K_{\max}\bar g\bar\tau)\bar\phi_K$, respectively, where $\bar\phi_K=\mu_\tau +K_{\max}\bar\tau(A_d+\bar\Omega\bar u) +\Delta_K(V_d+\bar\sigma)$ and $\Delta_K=\max\{|1-K_{\min}|,|1-K_{\max}|\}$.
\end{corollary}
\begin{proof}
Factor the delayed input transformation as $R(\psi(t))KR(\psi(t-\tau(t)))^\top=M(t)Q(t)$, where $M(t)=R(\psi(t))KR(\psi(t))^\top$ is symmetric positive definite and $Q(t)=R(\psi(t)-\psi(t-\tau(t)))$. The rotation mismatch $M(Q-I)v(t-\tau(t))$ and the feedforward mismatch $(I-M)(\dot p_d(t)-\hat\sigma_{xy}(t-\tau(t)))$ are incorporated into the perturbation term, whose norm is bounded by $\bar\phi_K$. Using $e^\top Me\ge K_{\min}\norm{e}^2$ and $\norm{M}\le K_{\max}$, the arguments in the proof of Theorem~\ref{thm:delay} yield the same inequality for $V$ with the replacements stated above. The result follows from Halanay's inequality \cite{halanay1966,fridman2014}, since the bounded time-varying delay is accounted for by the supremum over the fixed interval $[t-2\bar\tau,t]$. A time-varying delay also represents the zero-order hold of the command \cite{fridman2014}.
\end{proof}

\begin{remark}[Delay margins of the three control laws]\label{rem:margin}
Theorem~\ref{thm:delay} applies to any law with $k\le\gamma\le\bar g$ and therefore provides a common framework for comparing the three control laws. For proportional feedback, $\gamma\equiv k$, condition \eqref{eq:delaymargin} reduces to $k\bar\tau<1$. In contrast, the fixed-bound BLF gain grows unbounded near the prescribed boundary. Even with a numerical floor $m>0$ on its denominator, the resulting gain $\bar g\approx \frac{k}{m}$ yields a guaranteed delay margin of only $\bar\tau<\frac{m^2}{k}$. The less conservative condition $\bar g\bar\tau<\frac{3}{2}$ of \cite{yorke1970}, which applies because $\dot e(t) = -\gamma(t-\tau)e(t-\tau)$ decouples into two scalar equations with the same gain, leads to the same conclusion. The adaptive bound instead provides a design-dependent margin through $s_1$ and $\lambda_w$. The sensitivity of the fixed-bound BLF to delays can also be understood from its radial incremental gain $g=\frac{k(1+\norm{\xi}^2)}{(1-\norm{\xi}^2)^2}$. The corresponding frozen-gain dynamics $\dot e=-g\,e(t-\tau)$ become unstable when $g\tau>\frac{\pi}{2}$, illustrating how disturbances that drive the error toward the boundary may induce oscillations.
\end{remark}

% ===========================================================================
\section{Simulation Results}\label{sec:simulation}
\subsection{Simulation setup and scenarios}\label{sec:architecture}
\begin{table}[t]
\centering
\caption{EHGO tuning in MuJoCo simulation (lemniscate, $t\ge10$~s)}
\label{tab:ehgo}
\footnotesize\setlength{\tabcolsep}{2pt}
\begin{tabular}{@{}lccc@{}}
\toprule
Observer & RMS $\norm{e}$ [mm] & RMS $\norm{\tilde\sigma_{xy}}$ [m/s] & sat. [\%] \\
\midrule
$\varepsilon=0.02$, $\hat d=0.06$ & 38.6 & 0.208 & 6 \\
$\varepsilon=0.2$, $\hat d=0.06$ & 5.5 & 0.037 & 0 \\
$\varepsilon=0.02$, $\hat d=0.2$ & 12.0 & 0.065 & 0 \\
$\varepsilon=0.02$, LPF 1~Hz + notch & 13.2 & 0.075 & 0 \\
$\varepsilon=0.02$, notch only & 50.9 & 0.276 & 12 \\
\bottomrule
\end{tabular}
\end{table}

\begin{figure}[t]
\centering
\includegraphics{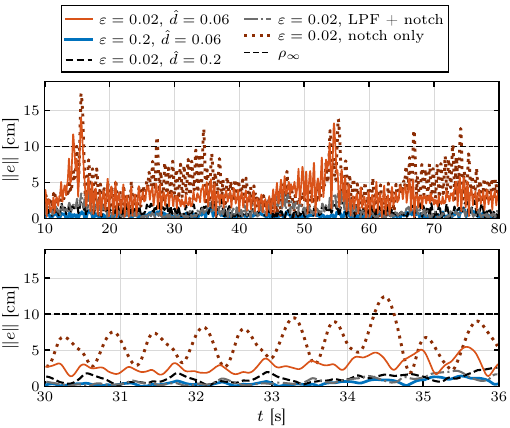}
\caption{Simulation: Go2 tracking error along the lemniscate in MuJoCo for the observer settings in Table~\ref{tab:ehgo}, showing the post-transient response (top) and a magnified view (bottom). Reducing the observer bandwidth or accounting for the gait delay eliminates the sustained oscillations of the fast observer.}
\label{fig:ehgo}
\end{figure}

\begin{figure}[t]
\centering
\includegraphics{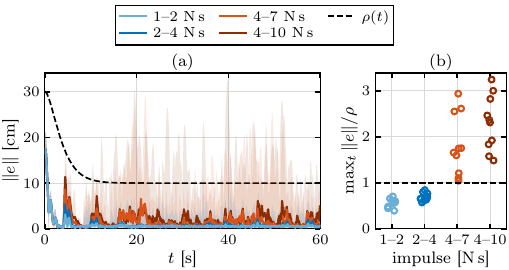}
\caption{Simulation: fixed-bound BLF tracking under random horizontal pushes on the Go2 in MuJoCo. Pushes lasting 0.2~s are applied in random directions every 4--7~s from $t=4$~s, with 10 runs per impulse range. (a) Tracking error over time, showing the median and shaded range. (b) Peak normalized error $\max_t\norm{\xi(t)}$ for each run. The dashed lines mark the prescribed bound in (a) and the violation threshold in (b).}
\label{fig:pushsim}
\end{figure}

\begin{figure*}[t]
\centering
\includegraphics[width=\textwidth]{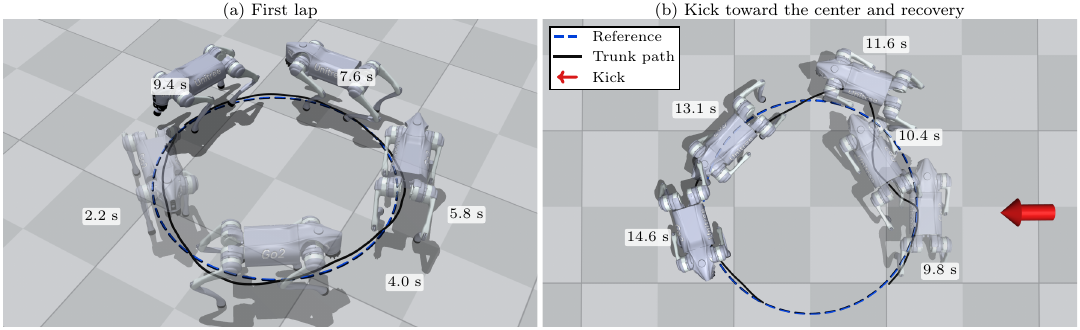}
\caption{Simulation: circular tracking on the Go2 emulator with the adaptive bound. (a) Nominal tracking during the first lap. (b) Response to a 10~N\,s kick applied toward the center over 0.1~s. Snapshots are spaced by 1.5--1.8~s, with lighter shades indicating earlier instants.}
\label{fig:simrender}
\end{figure*}

All simulations were conducted in Python on a Dell Precision 7780 laptop (Intel Core i7-13850HX, 32~GB of RAM, Ubuntu 22.04), using the Go2 model from MuJoCo Menagerie \cite{menagerie2022} in MuJoCo 3.14 \cite{todorov2012mujoco} with a physics step of 5~ms. Since the locomotion controller of the real Go2 is not accessible, it is replaced by a locomotion policy trained by reinforcement learning \cite{unitree_rl_mjlab} in mjlab \cite{zakka2026mjlab}, whose neural network maps body-velocity commands to joint targets at 50~Hz.

The architecture in Fig.~\ref{fig:architecture} applies the same controller, observer, and data logging to four interchangeable plants of increasing realism: the kinematic model \eqref{eq:model} with $\sigma=0$; a first-order model per channel with lag, delay, saturation, gain errors, drift, and noise; the Go2 in MuJoCo with the learned locomotion policy; and the real Go2 PRO commanded over WebRTC \cite{webrtc_connect}. To bridge simulation and hardware, the controller is first evaluated on a MuJoCo-based \emph{emulator} that reproduces the measured deadband, channel gains, and delay of the real robot, along with the link latency, jitter, and packet loss.

The loop runs at $T_s=0.02$~s in simulation and $T_s=0.05$~s on the emulator and the real robot. To mitigate startup transients, the reference follows $p_d(t)=p_r(s(t))$ along the nominal path $p_r$, with $\dot s=3\theta^2-2\theta^3$ and $\theta=\min\{\frac{t}{2\,\mathrm{s}},1\}$, and an analogous time scaling is used for stopping. The denominator of \eqref{eq:blf} is regularized as $\max\{1-\norm{\xi}^2,m\}$, with $m=0.02$, which remains inactive under the conditions of Theorem~\ref{thm:closed} if $\bar s^2\le1-m$. The adaptive widening \eqref{eq:widening} is implemented as $w_j = \max\{w_{j-1}e^{-\lambda_wT_s},\ \frac{\norm{e_j}}{s_1} - \rho_n(t_j),\ 0\}$. The command passes through translational and angular rate limits of 1--1.5~m/s$^2$ and 2--3~rad/s$^2$, respectively, and the applied command, delayed by $\hat d$, feeds the EHGO, which uses $\alpha_1=2$ and $\alpha_2=1$ and is integrated at the control period.

Four simulation studies are conducted with $k=1.5$~s$^{-1}$ and tangent heading along circular trajectories, starting with disturbance estimation on a first-order plant with process or odometry drift, tracking a circle of radius 1.5~m at 0.45~m/s with a constant bound $\rho=0.2$~m. Observer tuning is then examined on the Go2 in MuJoCo along the same circle and a lemniscate of half-width 2~m and period 39~s, with $\rho$ decreasing from 0.3 to 0.1~m ($\lambda=0.5$~s$^{-1}$). Once tuned, the loop is subjected to random pushes of 0.2~s on the trunk, with 10 seeds per impulse range, to assess the limitations of the fixed-bound BLF. These limitations motivate comparing the proportional law, the fixed-bound BLF, and the adaptive bound on the robot emulator along a circle of radius 0.7~m at 0.5~m/s, under impulses of 3--14~N\,s applied over 0.1~s toward the center after one lap, with five seeds per impulse and identical gains, observer settings, and input limits. The results follow in the same order.

\begin{figure}[t]
\centering
\includegraphics{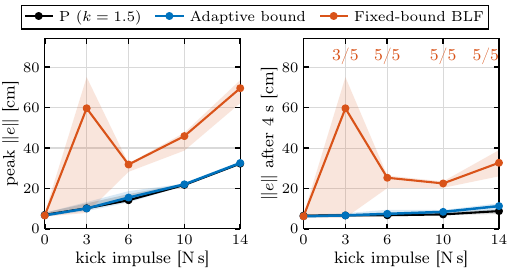}
\caption{Simulation: comparison of the three laws under impulsive disturbances on the Go2 emulator, with five seeds per impulse (median and range). Peak tracking error (left) and maximum error from 4~s after the kick (right), including the number of fixed-bound runs terminated by the geofence. All laws share the same gain, observer settings, and input limits.}
\label{fig:simkicks}
\end{figure}

\subsection{Observer on a first-order plant}\label{sec:simest}
Under process drift, disturbance compensation through the EHGO reduces the RMS tracking error from 62.9 to 12.3~mm (circle, $t\ge10$~s) without increasing the transient peak. Preserving the bound also depends on matching the controller and plant saturation schemes, as per-channel saturation combined with a radially saturated plant violates it ($\max\norm{\xi}=1.30$), whereas matched saturation preserves it ($0.98$). Disturbance compensation, however, cannot correct odometry drift: the measured error remains at 17.7~mm while the true error reaches 0.37~m, which calls for an absolute position reference.

\subsection{Observer tuning on the walking robot}\label{sec:simehgo}
The observer setting used on the first-order plant ($\varepsilon=0.02$, $\hat d=0.06$~s) produces a saturated limit cycle on the walking robot at approximately 0.86~Hz, half the stride frequency (Table~\ref{tab:ehgo}, Fig.~\ref{fig:ehgo}). The cause is the gait, which introduces an effective delay of approximately 0.2~s, well above the 0.02--0.08~s identified from velocity steps. As anticipated by Remark~\ref{rem:window}, reducing the observer bandwidth ($\varepsilon=0.2$) or accounting for this delay ($\hat d=0.2$~s) eliminates the oscillations. Since notch filtering at the stride frequency alone does not, the decisive factor is the observer bandwidth relative to the delay, not the stride harmonic.

With $\varepsilon=0.2$ and $\hat d=0.06$~s, the circle and lemniscate are tracked with an RMS error of about 5.4~mm and peak $\norm{\xi}$ of 0.77--0.78, and across 10 random initial conditions the RMS error ranges from 5 to 16~mm without bound violations. Although the identified first-order model reproduces the locomotion response between 0.2 and 7~Hz, it underestimates the gait delay, suggesting an $\varepsilon$ about two times too small. Tuning on the emulator instead yields stable responses for $\varepsilon\ge0.3$ across $\hat d\in[0.06,0.25]$~s. Since the nominal RMS error varies by less than 5\,\% between $\varepsilon=0.2$ and 0.5, we select $\varepsilon=0.5$ and $\hat d=0.2$~s for the experiments.

\subsection{Limitations of the fixed bound under random pushes}\label{sec:simpush}
Fig.~\ref{fig:pushsim} shows how the fixed-bound BLF responds to random pushes on the trunk. Impulses of up to 2--4~N\,s, which change the body velocity by at most 0.26~m/s, preserve the bound $\rho_\infty=0.1$~m across all ten runs, with a peak $\norm{\xi}$ of 0.84. Although stronger impulses of 4--10~N\,s violate the bound in every run, with peak normalized errors of 2.9--3.2, the robot remains upright. The fixed-bound BLF thus tolerates smaller disturbances than the underlying locomotion policy. As the next study shows, beyond this limit the fixed bound not only loses its guarantee but also destabilizes the loop.

\subsection{Comparison of the three laws under impulsive disturbances}\label{sec:simkicks}
Fig.~\ref{fig:simrender} illustrates the response of the adaptive bound to a 10~N\,s kick toward the center after one lap. As the robot is displaced by 22~cm, the bound widens to 0.44~m, which maintains $\norm{\xi}\le s_1=0.5$ and limits the feedback gain. The error then returns below 10~cm within 2.8~s, and the robot completes the second lap.

The comparison extends to all three laws under impulses of 3--14~N\,s, with five seeds per impulse, within the geofence of the experimental area (Fig.~\ref{fig:simkicks}). The proportional law, given by $R(\psi)u_{xy}=\dot p_d-\hat\sigma_{xy}+ke$, and the adaptive bound exhibit comparable peak errors and complete all 50 runs. In contrast, the fixed-bound BLF exhibits saturated oscillations from impulses of 3~N\,s onward, although the proportional law peaks at only 10~cm for such a kick, and the geofence stops 18 of the 20 disturbed fixed-bound runs. The oscillations persist even when the rate limit is increased to 4~m/s$^2$, consistent with the gain-delay interaction described in Remark~\ref{rem:margin}.

On the emulator, proportional feedback oscillates for $k\ge3.5$~s$^{-1}$ but not for $k=2.5$~s$^{-1}$, suggesting, under a pure-delay approximation ($k\tau=\frac{\pi}{2}$), an effective loop delay of 0.45--0.63~s, well above that of the real robot. The adaptive bound nevertheless remains stable in these tests, although this delay exceeds the conservative margin of 0.32~s given by \eqref{eq:delaymargin}.

% ===========================================================================
\section{Experimental Results}\label{sec:experiments}
\subsection{Setup and characterization}\label{sec:setup}
The experiments were conducted on a Go2 PRO (firmware 1.1.11) using only body-velocity commands, which the laptop sent through the robot's Wi-Fi access point and the consumer WebRTC interface with an open-source client \cite{webrtc_connect}. Since these commands decay in about one second, the laptop re-sent the last one at 50~Hz while running the control loop at $T_s = 0.05$~s. Characterizing the link without motion revealed a state frequency of 20.0~Hz, a median round-trip time of 18.8~ms, jitter of a few milliseconds, and 2--4\,\% of late messages. As in the emulator, a safety layer limited the speed, yaw rate, and their rates, and stopped the robot outside the geofence of the 3.5$\times$3.0~m experimental area.

The robot exhibits a walking-start deadband, moving from standstill only when $v_x \gtrsim 0.20$~m/s, $v_y \gtrsim 0.15$--$0.25$~m/s, or $\omega_z \gtrsim 0.4$--$0.5$~rad/s. Despite the jumps in $\sigma$ at these thresholds, not covered by Assumption~\ref{ass:dist}, go-to-point tests with the EHGO over 0.8--1.6~m yielded final errors below 1~cm. Beyond the deadband, each channel is approximated by a first-order model with delay, whose identified parameters (Table~\ref{tab:ident}) define the emulator and inform the delay-margin analysis.

\begin{table}[t]
\centering
\caption{Identified first-order model of the real Go2 (odometry units)}
\label{tab:ident}
\begin{tabular}{@{}lcccc@{}}
\toprule
Channel & $K$ & $T$ [s] & $d$ [s] & NRMSE \\
\midrule
$v_x$ & 0.65 & 0.075 & 0.15 & 0.26 \\
$v_y$ & 0.49 & 0.063 & 0.15 & 0.34 \\
$\omega_z$ & 0.75 & 0.124 & 0.10 & 0.41 \\
\bottomrule
\end{tabular}
\end{table}

Floor measurements show that the leg odometry, the only measurement available, underestimates distances by a factor of $1.22\pm0.02$, consistently across speeds and directions. Correcting the displacement by this factor in the adapter brings the forward and lateral gains to about 0.79 and 0.60 in real meters without altering the gyroscope-based yaw.

We first examine fixed-bound tracking and its limitations before comparing the three laws under disturbances.

\subsection{Fixed-bound tracking and its limitations}\label{sec:circle}
\begin{figure}[t]
\centering
\includegraphics{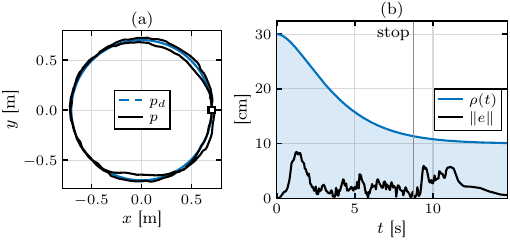}
\caption{Experiment: circular tracking on the real Go2 at the highest speed tested ($R=0.7$~m, 0.9~m/s) over two laps with a smooth stop. (a) Measured and reference paths. (b) Tracking error and prescribed bound $\rho(t)$.}
\label{fig:circle09}
\end{figure}

The fixed-bound BLF law \eqref{eq:blf} with the EHGO was evaluated on circles at 0.225--0.9~m/s, with tangent heading, two laps, smooth start and stop, $k=1.5$~s$^{-1}$, $k_\psi = 2$~s$^{-1}$, and $\rho$ decreasing from 0.3 to 0.1~m ($\lambda = 0.5$~s$^{-1}$). Across all speeds, the RMS error remained within 0.9--2.8~cm with $\norm\xi \le 0.68$ during the cruise phase, from 3~s to the start of the final stop (Table~\ref{tab:circle}). Even at the highest speed, the error of the run in Fig.~\ref{fig:circle09} remained within the bound through the final stop.

To keep the reference feasible, the input limits were increased with speed, leaving at least 20\,\% of headroom over the required command. This margin matters even at the lowest speed, where a channel gain of 0.65 requires about 0.35~m/s, making tracking infeasible with $\bar u = 0.3$~m/s. With the chosen limits, no undisturbed run saturated during the cruise phase, and only at 0.9~m/s did the rate limiter become active (Table~\ref{tab:feas}).

\begin{table}[t]
\centering
\caption{Circular tracking on the real Go2 (cruise phase, odometry-based errors)}
\label{tab:circle}
\footnotesize\setlength{\tabcolsep}{2.4pt}
\begin{tabular}{@{}cccccccc@{}}
\toprule
$v$ [m/s] & $R$ [m] & $\omega$ [rad/s] & $(\bar u,\bar\omega)$ & runs & RMS [cm] & max [cm] & $\max\norm{\xi}$ \\
\midrule
0.225 & 0.6 & 0.375 & (0.6, 0.8) & 3 & 1.6--2.0 & 4.7--6.5 & 0.47--0.65 \\
0.35 & 0.6 & 0.583 & (0.6, 0.8) & 1 & 1.4 & 3.6 & 0.36 \\
0.50 & 0.6 & 0.833 & (0.8, 1.2) & 1 & 1.2 & 3.0 & 0.28 \\
0.60 & 0.7 & 0.857 & (1.0, 1.6) & 1 & 0.9 & 1.8 & 0.14 \\
0.75 & 0.7 & 1.071 & (1.0, 1.6) & 1 & 1.4 & 2.9 & 0.20 \\
0.80 & 0.7 & 1.143 & (1.0, 1.6) & 1 & 1.8 & 3.5 & 0.22 \\
0.90 & 0.7 & 1.286 & (1.2, 1.8) & 7$^\ast$ & 1.7--2.8 & 3.0--9.2 & 0.25--0.68 \\
\bottomrule
\multicolumn{8}{@{}p{\columnwidth}@{}}{\footnotesize $^\ast$Undisturbed runs out of 12; the remaining five include pushes by foot.}
\end{tabular}
\end{table}

\begin{table}[t]
\centering
\caption{Condition \eqref{eq:feas2} and limit activity on the real Go2}
\label{tab:feas}
\footnotesize\setlength{\tabcolsep}{3pt}
\begin{tabular}{@{}lcccc@{}}
\toprule
$v$ [m/s] (runs) & $\max\norm\xi$ & margin of \eqref{eq:feas2} [m/s] & sat. [\%] & limiter [\%] \\
\midrule
0.225 (3) & 0.47--0.65 & $-0.07$ to $+0.13$ & 0 & 0 \\
0.35 (1) & 0.36 & $+0.06$ & 0 & 0 \\
0.50 (1) & 0.28 & $+0.17$ & 0 & 0 \\
0.60 (1) & 0.14 & $+0.34$ & 0 & 0 \\
0.75 (1) & 0.20 & $+0.15$ & 0 & 0 \\
0.80 (1) & 0.22 & $+0.08$ & 0 & 0 \\
0.90 (7) & 0.25--0.68 & $-0.16$ to $+0.15$ & 0 & 0--20.0 \\
0.90, moderate push & 0.99 & $\ll 0$ & 1.7 & 9.6 \\
0.90, strong push & 3.60 & --- & 65.1 & 69.7 \\
\bottomrule
\multicolumn{5}{@{}p{\columnwidth}@{}}{\footnotesize Cruise phase. Margin: $\min_t$ of $\bar u$ minus the right side of \eqref{eq:feas2}, with $\bar s$ the observed $\max\norm\xi$ and $\norm{\hat\sigma_{xy}(t)}$ in place of $M_0+\mu$. Sat.: fraction of time with the law \eqref{eq:blf} above $\bar u$; limiter: fraction with the rate limiter active.}
\end{tabular}
\end{table}

Tracking accuracy did not deteriorate with speed, and the slowest circle was among the worst cases because its command lies close to the walking-start threshold. Between 0.5 and 0.8~m/s, the effective gains remained constant at 1.07 in speed and 0.90 in yaw rate, without evidence of physical saturation. The only bound violations occurred during braking in two of the seven undisturbed runs at 0.9~m/s (peak $\norm\xi$ of 1.15--1.19), where the 2~s stop proved too short.

The\label{sec:pushes} limitations of the fixed bound became apparent when the trunk was pushed by foot toward the center in five runs at 0.9~m/s (Table~\ref{tab:circle}). With a moderate push (13~cm), the error remained within the bound (peak $\norm{\xi}=0.99$) and returned below $0.5\rho$ in about 0.3~s. Under the strongest push (37~cm, peak $\norm{\xi}=3.6$), however, the requested command reached 35~m/s against a rate limit of 1~m/s$^2$. The robot then oscillated along the path, with deviations of up to 46~cm and a period of about 2.4~s, until the geofence stopped it after 4~s. This behavior, consistent with the gain-delay interaction of Remark~\ref{rem:margin}, motivates the adaptive bound.

\subsection{Comparison of the three laws}\label{sec:disturbance}
The proportional law, the fixed-bound BLF \eqref{eq:blf}, and the adaptive bound ($s_1=0.5$, $\lambda_w=0.15$~s$^{-1}$) were compared on a circle of radius 0.7~m at 0.5~m/s. To isolate the effect of the bound, all three shared the gain $k=1.5$~s$^{-1}$, observer, and limits ($\bar u=1.0$~m/s, $\bar\omega=1.6$~rad/s), and were alternated run by run without retuning. After one lap, lateral velocity pulses toward the center were added to the command before the safety layer, unknown to the controller and observer. Three pulse levels were tested, moderate, strong, and extreme (0.15, 0.3, and 0.4~m/s, held for 0.3--0.4~s), with three runs per law and level, complemented by foot kicks toward the center as in Section~\ref{sec:pushes}. To assess repeatability, the whole comparison was run again with identical settings in an independent session under an overhead camera (Fig.~\ref{fig:teaser}).

\begin{figure}[t]
\centering
\includegraphics{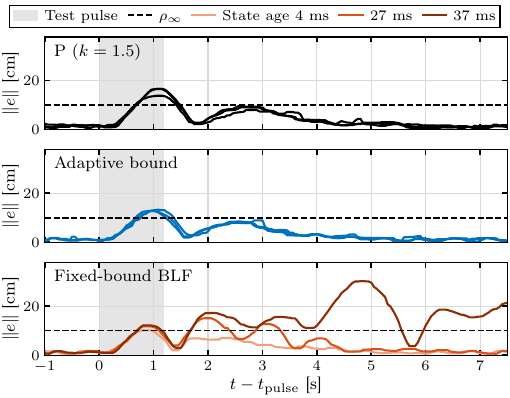}
\caption{Experiment: response to the extreme test pulse (0.4~m/s toward the center, shaded) on the real Go2, with three runs per law at the same gain. The fixed-bound BLF recovers, oscillates, or enters a sustained oscillation in runs with different mean state ages (legend).}
\label{fig:pulse}
\end{figure}

\begin{figure}[t]
\centering
\includegraphics{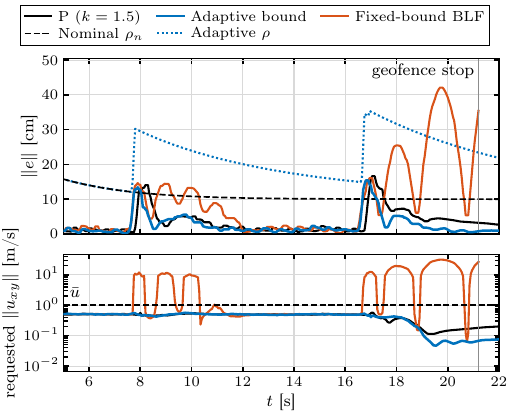}
\caption{Experiment: response of the three laws to two foot kicks toward the center (one per lap) on the real Go2. Top: tracking error and nominal and adaptive bounds. Bottom: planar command before saturation. The fixed-bound BLF requests up to 32~m/s and exhibits growing oscillations after the second kick until the geofence stops the robot.}
\label{fig:kicks}
\end{figure}

\begin{figure*}[t]
\centering
\includegraphics{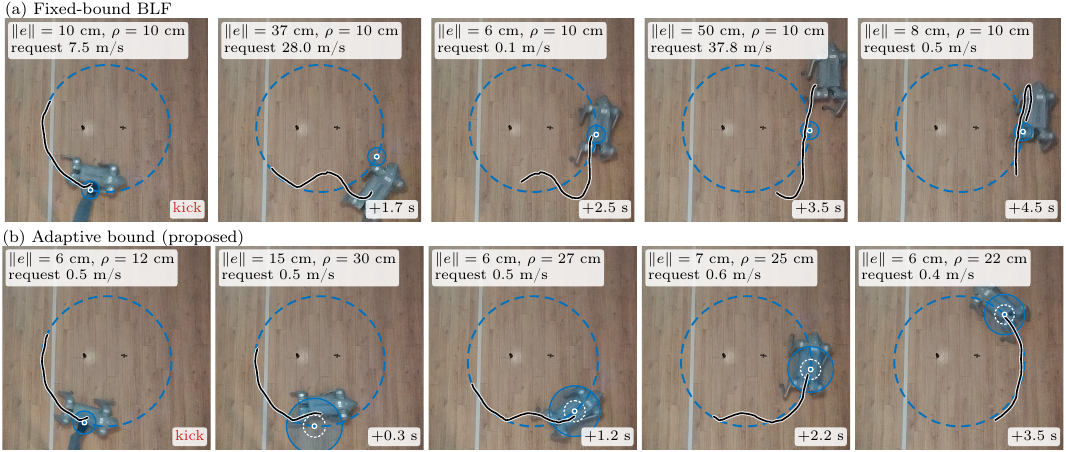}
\caption{Experiment: overhead-camera frames of the real Go2 after a foot kick toward the center ($R=0.7$~m, 0.5~m/s, same gain $k$). (a) The fixed-bound BLF requests up to 38~m/s and exhibits sustained oscillations, whereas (b) the adaptive bound widens and recovers with a nominal command. The black line traces the last 2.5~s of the path, and the disk represents the bound of radius $\rho$ around $p_d$ (white dashed: $\rho_n$). Requests are planar commands before saturation.}
\label{fig:snapshots}
\end{figure*}

\begin{table*}[t]
\centering
\caption{Test pulses on the real Go2 (circle $R=0.7$~m at 0.5~m/s, same gain $k$, three runs per cell unless noted; mean and range)}
\label{tab:dist}
\footnotesize\setlength{\tabcolsep}{3.5pt}
\begin{tabular}{@{}llcccccc@{}}
\toprule
Pulse & Law & peak $\norm e$ [cm] & peak $\frac{\norm e}{\rho_n}$ & outside $\rho_n$ [s] & max gain [s$^{-1}$] & max request [m/s] & oscillating runs \\
\midrule
\multirow{3}{*}{0.15~m/s} & proportional & 4.4 (3.9--5.2) & 0.41 & 0 & 1.5 & 0.53 & 0/3 \\
 & fixed bound & 4.4 (4.1--4.7) & 0.41 & 0 & 2.2 & 0.59 & 0/3 \\
 & adaptive bound & 4.2 (3.7--4.6) & 0.39 & 0 & 1.8 & 0.54 & 0/3 \\
\midrule
\multirow{3}{*}{0.3~m/s} & proportional & 10.1 (9.7--10.8) & 0.95 (0.92--1.02) & 0.08 (0--0.25) & 1.5 & 0.58 & 0/3 \\
 & fixed bound$^\ast$ & 9.1 & 0.86 & 0 & 8.0 & 0.90 & 0/1 \\
 & adaptive bound & 9.3 (8.9--9.7) & 0.87 (0.84--0.91) & 0 & 2.1 & 0.55 & 0/3 \\
\midrule
\multirow{3}{*}{0.4~m/s} & proportional & 15.6 (13.7--16.6) & 1.48 (1.30--1.57) & 0.73 (0.70--0.75) & 1.5 & 0.59 & 0/3 \\
 & fixed bound & 18.4 (10.1--30.1) & 1.80 (0.95--2.98) & 2.20 (0--5.10) & 75 & 14.2 (8.1--23.1) & 2/3 \\
 & adaptive bound & 12.9 (12.7--13.2) & 1.22 (1.21--1.25) & 0.53 (0.50--0.60) & 2.1 & 0.59 (0.58--0.61) & 0/3 \\
\bottomrule
\multicolumn{8}{@{}p{0.95\textwidth}@{}}{\footnotesize Pulse: lateral velocity pulse toward the center (held 0.3, 0.3 and 0.4~s; ramps 0.15, 0.3 and 0.4~s). Gain: \eqref{eq:gain}, or $k$ for the proportional law. Request: planar law before saturation ($\bar u=1$~m/s). Oscillating: the error left $\rho_n$ again after returning (one of the two runs recovered). Peaks: 0.25~s running median, which removes samples distorted by Wi-Fi gaps. $^\ast$One run.}
\end{tabular}
\end{table*}

Without disturbances, all three laws achieved an RMS error of 1.2~cm ($\max\norm{\xi}\le0.23$, three runs each) and the adaptive bound never widened, as confirmed by ten runs in the independent session (RMS error 1.1--1.4~cm). The same held at higher speeds, with RMS errors of 1.6~cm at 0.75~m/s and 2.6--3.7~cm at 0.9~m/s. Only in one run at 0.9~m/s did the law reach $\bar u$, and the bound then widened to 35~cm instead of raising the gain, without oscillation.

Differences emerged as the disturbance increased (Table~\ref{tab:dist} and Fig.~\ref{fig:pulse}). While all three laws remained within the bound under the moderate pulse, the strong pulse already raised the fixed-bound gain to 8~s$^{-1}$. Under the extreme pulse, the adaptive bound reduced the peak deviation and time outside the nominal bound relative to the proportional law by 17\,\% and 27\,\%, respectively, with a similar peak reduction in the independent session (18\,\%, 12.1--13.0 vs.\ 15.1--15.6~cm). In contrast, the fixed-bound BLF reached its maximum gain ($\frac{k}{m}=75$~s$^{-1}$) and saturated, recovering at a mean state age of 4~ms, oscillating before recovering at 27~ms, and entering a sustained oscillation at 37~ms (Fig.~\ref{fig:pulse}, bottom). Consistent with the delay margins of Remark~\ref{rem:margin}, the adaptive bound never oscillated.

The foot kicks of Fig.~\ref{fig:kicks} further illustrated these differences. After kicks of 13--14~cm, the adaptive bound widened to 27--30~cm instead of raising the gain, consistent with Theorem~\ref{thm:delay}. The command thus stayed near 0.55~m/s while the error returned within 3~cm in 2.95--3.15~s, compared with 3.1--3.4~s for the proportional law. In contrast, the fixed-bound BLF oscillated after the first kick and was stopped by the geofence after the second. This oscillation recurred in the independent session (Fig.~\ref{fig:snapshots}), whereas the adaptive bound returned within 3~cm in 1.8~s. Across both sessions, the adaptive bound and the proportional law recovered from kicks of 11--20~cm without oscillation, but the adaptive bound shortened the average time outside $\rho_n$ from 0.51 to 0.30~s (ten excursions each), a reduction of 40\,\%.

The delay margins of Section~\ref{sec:adaptive} explain these differences. The gait response (0.10--0.15~s), the communication link ($\approx$10~ms), and the state age and zero-order hold (up to one sampling period each) amount to an effective loop delay of up to 0.26~s. With $\Gamma = 0.16$~s$^{-1}$ for \eqref{eq:rho}, the adaptive bound yields $\bar g = 2.16$~s$^{-1}$ and a delay margin of 0.32~s (Theorem~\ref{thm:delay}). However, accounting for the measured channel gains through Corollary~\ref{cor:gains} ($K_{\min}=0.60$ lateral and 0.79 forward, $K_{\max}=1.07$) reduces this margin to 0.17--0.22~s, below the effective delay, so the stability observed on the robot extends beyond this sufficient condition. In contrast, for the fixed-bound BLF with $m=0.02$, Theorem~\ref{thm:delay} and Yorke's condition yield margins of only 0.27~ms and 20~ms, respectively. The frozen-gain threshold of Remark~\ref{rem:margin}, $\norm\xi>0.69$ for $\tau=0.2$~s, also agrees with the onset of its oscillations on the emulator near $\norm\xi\approx0.7$.

\subsection{Discussion and limitations}
Since the controller relies on the robot's own odometry, the reported errors and guarantees refer to this measurement, whereas the deviation on the floor also reflects odometry drift (about 1.5\,\% of the traveled distance after two laps) and a possible 2\,\% yaw scale error, which only an external reference, such as motion capture, can quantify. Even for this measurement, the guarantees have limitations. Theorem~\ref{thm:closed} assumes continuous time without delay, sampling, or rate limiting, and an observer faster than the one used on the robot, while the conservative ultimate bound of Theorem~\ref{thm:delay}, about 0.5~m for $\bar\tau=0.2$~s, leaves the return of $\rho$ to $\rho_n$ observed but not guaranteed. Finally, because the foot kicks are uncalibrated, the repeatable comparison relies on test pulses that cannot reproduce the instantaneous displacement of a physical impact, and with two or three runs per condition the comparisons remain indicative rather than statistically conclusive.

% ===========================================================================
\section{Conclusion}\label{sec:conclusion}
This paper presented a normalized BLF law with an extended high-gain observer for trajectory tracking on a commercial quadruped using only body-velocity commands. Accurate tracking requires an observer bandwidth below the inverse of the effective gait delay, a controller saturation matching that of the plant, and a feasible reference. Since the gain growth of the fixed-bound BLF makes it sensitive to delays, the adaptive bound limits the feedback gain by construction and provides an explicit delay margin without compromising nominal accuracy. Experiments on the Go2 PRO confirmed this accuracy during circular tracking at 0.225--0.9~m/s, with RMS errors of 0.9--3.7~cm, while velocity pulses and foot kicks revealed the benefits of adapting the bound. In addition to avoiding the oscillations of the fixed-bound BLF, the adaptive bound reduced the peak deviation under the extreme pulse by 17--18\,\% and the time outside the nominal bound after kicks by 40\,\% relative to the proportional law. Future work will address external ground-truth measurements and adaptive bounds that anticipate disturbances using the observer estimate.

\bibliographystyle{IEEEtran-doi}
\bibliography{references}

\end{document}